\documentclass[11pt]{article} 
\usepackage[left=2.5cm, right=2.5cm, top=1.785cm, bottom=2.0cm]{geometry}

\usepackage[utf8]{inputenc}
\usepackage{amsmath}
\usepackage{amsfonts}
\usepackage{amssymb}
\usepackage{mathtools}
\usepackage{varwidth}
\usepackage[linesnumbered, boxed, ruled]{algorithm2e}
\usepackage{listings}
\usepackage{mathrsfs}
\usepackage{times}
\usepackage{float}
\usepackage{color}
\usepackage{setspace}
\usepackage{color,soul}

\usepackage{amsmath,amsfonts,amsthm,eucal}
\usepackage{enumerate}
\usepackage{color}
\usepackage{tabularx}
\usepackage{siunitx}
\usepackage{empheq}
\usepackage[titletoc, title]{appendix}
\usepackage[tableposition=below]{caption}

\usepackage[
pdfstartview=XYZ,
bookmarks=true,
colorlinks=true,
linkcolor=blue,
urlcolor=blue,
citecolor=blue,
pdftex,
bookmarks=true,
linktocpage=true,   
hyperindex=true
]{hyperref}

\usepackage{lipsum}
\usepackage[FIGBOTCAP,TABTOPCAP,tight]{subfigure}

\usepackage{graphicx}
\usepackage{epstopdf}
\usepackage{booktabs} 
\usepackage{makecell}
\usepackage{tikz,mathpazo}
\usetikzlibrary{shapes.geometric, arrows}
\usepackage{caption}

\theoremstyle{definition}

\usepackage{longtable}
\usepackage{adjustbox}
\usepackage{framed}
\usepackage{hyperref}

\usepackage[colorinlistoftodos]{todonotes}

\usepackage{amsmath}

\usepackage{nicefrac}
\usepackage{multirow}
\usepackage{hhline}
\usepackage{lineno}
\usepackage{import}
\usepackage{epstopdf}
\usepackage{subcaption}
\usepackage{mathtools}
\usepackage{transparent}

\usepackage{cancel}
\usepackage{empheq}
\usepackage{booktabs}
\usepackage{cleveref}

\crefname{equation}{Eq.}{Eqs.}
\usepackage{soul}
\usepackage{courier}

\SetKwInput{KwInput}{Input}
\SetKwInput{KwOutput}{Output}

\definecolor{tbf}{RGB}{255,0,0} 
\definecolor{txue}{RGB}{0,0,255}

\usepackage{authblk}
\usepackage{listings}
\usepackage{titlesec}
\usepackage[numbers,sort&compress]{natbib}

\newcommand\keywords[1]{\textbf{Keywords}: #1}

\title{\Large Incremental Rotation Regularization for Third Medium Contact with First-Order Finite Elements} 

\begin{document}

\author{Xinyu Wang\normalsize}
\author{Guangjin Mou\normalsize}
\author{Bingbing Xu\normalsize
    \thanks{Corresponding authors:
    \textit{xubingbingdut@gmail.com} (B. Xu);
    \textit{cetxue@ust.hk} (T. Xue).}}
\author{Tianju Xue\normalsize\textsuperscript{*}}

\affil{\footnotesize Department of Civil and Environmental Engineering,
Hong Kong University of Science and Technology, HKSAR, China}
\date{}
\maketitle

\vspace{-30pt}

\begin{abstract}
The third medium contact (TMC) method provides an implicit treatment of contact through the constitutive response of a fictitious compliant medium. In finite deformation problems, appropriate regularization is required to prevent excessive distortion of the third medium and maintain numerical stability. Many existing regularization techniques involve second-order spatial derivatives of the displacement field, generally requiring higher-order finite elements or additional degrees of freedom. In this work, we propose an element-wise regularization based on linearized incremental rotation for first-order finite elements, combined with a third medium material model comprising a volumetric barrier and a Biot strain energy. The proposed regularization penalizes deviations of the incremental rotation from its value at the element center, thereby controlling local variations in rotation without directly penalizing the symmetric part of the incremental displacement gradient. As only first-order spatial derivatives of the displacement field are involved, the formulation enables the use of first-order quadrilateral and hexahedral elements without introducing auxiliary fields. Numerical examples involving large deformation contact and self-contact in two and three dimensions demonstrate the accuracy and robustness of the proposed formulation. Comparisons with existing regularization schemes further assess its computational efficiency, and its applicability to topology optimization involving self-contact is demonstrated.
\end{abstract}


\section{Introduction}
\label{sec:intro}
The numerical treatment of contact problems using the finite element method (FEM) has been extensively studied owing to its importance in a wide range of engineering applications~\cite{wriggers2006computational,wriggers1995finite,laursen2003computational}. Conventional contact formulations generally involve two key aspects: the enforcement of contact constraints through penalty, Lagrange multiplier, augmented Lagrangian, or barrier methods~\cite{bertsekas2014constrained,papadopoulos1998lagrange,popp2009finite}, and the discretization of contact interfaces using node-to-node, node-to-surface, or mortar methods~\cite{hughes1976finite,zavarise2009node,zavarise2009modified}. These formulations generally require explicit contact search and specialized algorithms for constraint enforcement, particularly in problems involving large deformations and evolving contact interfaces.

An alternative to conventional contact formulations is the third medium contact (TMC) method, originally introduced by Wriggers et al.~\cite{wriggers2013finite}. Contact is modeled implicitly through the constitutive response of a fictitious medium, thereby avoiding explicit contact search and the direct treatment of inequality constraints. The method has attracted renewed interest in density-based topology optimization~\cite{frederiksen2026matlab, Bluhm2021}, where the void phase naturally accommodates the third medium and contact interfaces are not known a priori. The method has also been applied to the design of mechanical metamaterials~\cite{DALKLINT2023116424}. Further developments include the modeling of pneumatically actuated systems~\cite{FALTUS2024117262,XU2026106617}, with relevance to soft robotics~\cite{MEHTA2025118123}. The method has also been extended to frictional contact~\cite{FREDERIKSEN2024117412}.

A challenge in TMC is to maintain the numerical stability of the third medium, which should remain sufficiently compliant to minimize non-physical forces before contact while accommodating severe compression and shear during contact. Appropriate regularization is therefore required to control excessive element distortion and improve the robustness of the nonlinear solver. Bluhm et al.~\cite{Bluhm2021} introduced the Hu-Hu regularization, in which the strain energy of the third medium is supplemented by a term penalizing the Hessian of the displacement field. This regularization was subsequently applied to the design of nonlinear elastic springs and self-contacting structures~\cite{BLUHM2023104552, Frederiksen2024}. The approach was further improved by Frederiksen et al.~\cite{FREDERIKSEN2025117595} through the HuHu-LuLu regularization, which reduces the penalization of bending and quadratic compression modes while retaining control over undesirable skew deformation modes. Other approaches target specific deformation measures. Faltus et al.~\cite{FALTUS2024117262} proposed a regularization based on the gradients of pseudo-rotation and volume change. Xu et al.~\cite{XU2026106617} developed a regularization based on the incremental rotation gradient for three-dimensional contact problems. However, these gradient-based regularizations involve second-order spatial derivatives of the displacement field, whose direct evaluation generally requires higher-order finite elements, increasing computational cost and implementation complexity.

Several regularization schemes have been developed to enable first-order finite element discretization. Wriggers et al.~\cite{WRIGGERS2025117740} introduced auxiliary fields to approximate the rotation gradient in two dimensions. The approach was further developed in~\cite{Wriggers2025} using the skew-symmetric part of the deformation gradient, allowing its extension to three dimensions. Von Zabiensky et al.~\cite{VONZABIENSKY2026104489} developed a neighbored-element method in which the additional regularization fields are solved in a staggered manner, thereby reducing the number of global unknowns. More recently, Vorwerk et al.~\cite{VORWERK2027119416} introduced a mixed finite element formulation, in which regularization acts on the gradient of an independent auxiliary field weakly coupled to the deformation gradient. Despite their compatibility with first-order elements, these formulations require auxiliary fields, complicating the discretization and solution procedures. Without introducing additional degrees of freedom, Dahlberg et al.~\cite{DAHLBERG2026118801} developed a regularization based on an approximation of the rotation gradient, which avoids penalizing stretch deformation modes. Faltus et al.~\cite{faltus2026deformation} proposed a deformation gradient averaging regularization, in which deviations of the deformation gradient from its value at the element center are penalized. However, this approach also penalizes variations in the symmetric part of the deformation gradient, potentially introducing artificial stiffness into the third medium.

Building on these recent developments, the present work proposes an element-wise regularization based on linearized incremental rotation for third medium contact. By penalizing deviations of the incremental rotation from its value at the element center, the proposed scheme controls local variations in rotation without directly penalizing the symmetric part of the incremental displacement gradient. The main contributions of this work are summarized as follows: (1) a displacement-based regularization compatible with first-order quadrilateral and hexahedral elements, requiring only first-order spatial derivatives of the displacement field and no auxiliary fields; and (2) a constant regularization tangent matrix resulting from the quadratic dependence of the regularization energy on the displacement increment, allowing its precomputation and reuse for a fixed reference mesh and regularization parameter.

The remainder of this paper is organized as follows. Sec.~\ref{sec:computational framework} introduces the third medium contact formulation and the proposed regularization. Sec.~\ref{sec: Variational formulation} presents the variational formulation and finite element discretization. Numerical examples are provided in Sec.~\ref{Sec:examples} to assess the performance of the proposed approach. Finally, conclusions are drawn in Sec.~\ref{Sec:conclusion}. The source code of the proposed framework is
available on \href{https://github.com/CMSL-HKUST/TMC}{CMSL-HKUST/TMC}.

\section {Third medium contact formulation}
\label{sec:computational framework}
\begin{figure}[H] \centering
    {\includegraphics[width=0.8\textwidth]{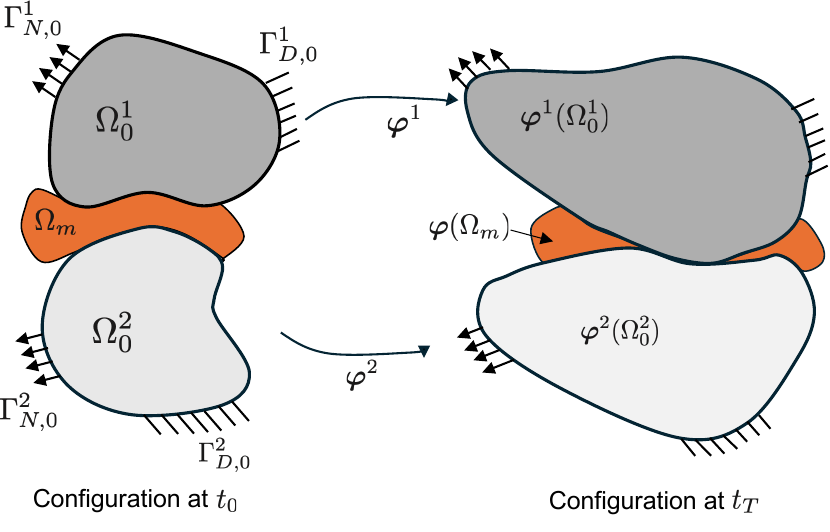}}
    \caption{Illustration of two deformable solids interacting through a third medium occupying $\Omega_m$. The mapping $\boldsymbol{\varphi}$ describes the motion from the reference to the current configuration.} \label{fig:0}
\end{figure}

We consider two deformable solids occupying the regions
$\Omega_0^i \subset \mathbb{R}^d$ ($i=1,2$) in the reference
configuration, where $d$ denotes the spatial dimension.
The boundaries of each solid include the Dirichlet boundary
$\Gamma_{D,0}^i$ and the Neumann boundary $\Gamma_{N,0}^i$,
as illustrated in Fig.~\ref{fig:0}. A fictitious medium occupying the reference region $\Omega_m$ is introduced between the two solids. The motion of the solids and the third medium is described
by the mapping $\boldsymbol{\varphi}$ from the reference
to the current configuration. The formulation is presented in terms of its kinematics, strain energy densities, and regularization potential.

\subsection{Kinematics and energy formulation}
\label{sec:weak form}
Finite deformations are considered for both the solids
and the third medium, with all quantities formulated in the reference configuration. The motion of a material point from its reference position
$\boldsymbol{X}$ to its current position $\boldsymbol{x}$
is described by
\begin{equation}
    \boldsymbol{x}
    = \boldsymbol{\varphi}(\boldsymbol{X},t)
    = \boldsymbol{X}+\boldsymbol{u}(\boldsymbol{X},t),
\end{equation}
where $\boldsymbol{u}$ denotes the displacement field.
The deformation gradient $\boldsymbol{F}$ and its determinant 
$J$ are defined as
\begin{equation}
    \boldsymbol{F}
    = \frac{\partial \boldsymbol{x}}{\partial \boldsymbol{X}}
    = \boldsymbol{I}+\nabla_{\boldsymbol{X}}\boldsymbol{u},
    \qquad
    \qquad J=\det\boldsymbol{F},
\end{equation}
where $\nabla_{\boldsymbol{X}}$ denotes the gradient operator 
with respect to the reference configuration.
The right polar decomposition of $\boldsymbol{F}$ yields
\begin{equation}
    \boldsymbol{F}=\boldsymbol{R}\boldsymbol{U},
    \qquad
    \boldsymbol{U}=\boldsymbol{C}^{1/2},
    \qquad
    \boldsymbol{C}=\boldsymbol{F}^{\mathrm{T}}\boldsymbol{F},
\end{equation}
where $\boldsymbol{I}$ is the identity tensor and
$\nabla_{\boldsymbol{X}}$ denotes the gradient operator
with respect to the reference coordinates, and $\boldsymbol{C}$ is the right Cauchy--Green deformation 
tensor.

For the quasi-static contact problems considered in this work,
the total potential energy of the system is given by
\begin{equation}
    \Pi(\boldsymbol{u}) =
    \underbrace{
        \sum_{i=1}^{2}
        \int_{\Omega_0^i} W_s(\boldsymbol{F}) \, \mathrm{d}V
        + \int_{\Omega_m} W_m(\boldsymbol{F}) \, \mathrm{d}V
    }_{\Pi_{\mathrm{internal}}}
    -
    \underbrace{
        \sum_{i=1}^{2}
        \left(
            \int_{\Omega_0^i}
            \boldsymbol{b}_0^i \cdot \boldsymbol{u} \, \mathrm{d}V
            +
            \int_{\Gamma_{N,0}^i}
            \overline{\boldsymbol{t}}_0^i
            \cdot \boldsymbol{u} \, \mathrm{d}A
        \right)
    }_{\Pi_{\mathrm{external}}}
    + \Pi_{\mathrm{reg}}.
    \label{eq:total_potential}
\end{equation}
Here, $\Pi_{\mathrm{internal}}$ represents the strain energy 
stored in the solids and the third medium, with $W_s$ and $W_m$ 
denoting their respective strain energy densities.
The term $\Pi_{\mathrm{external}}$ denotes the potential 
associated with the external loads, where $\boldsymbol{b}_0^i$ 
and $\overline{\boldsymbol{t}}_0^i$ are the body force and 
prescribed surface traction, respectively. The regularization potential $\Pi_{\mathrm{reg}}$ is introduced to suppress excessive distortion of the
third medium elements and improve numerical stability.
Its specific form is introduced in Sec.~\ref{sec:Regularization term}.

\subsection{Strain energies for the solid and third medium}
\label{sec:Strain energy}
The solids are modeled as compressible neo-Hookean
materials, with the strain energy density $W_s$ in
Eq.~\eqref{eq:total_potential} decomposed into volumetric
and isochoric contributions as
\begin{equation}
    W_s(\boldsymbol{F}) =
    \frac{K}{2}(\ln J)^2
    + \frac{\mu}{2}
    \left(J^{-2/3}\operatorname{tr}(\boldsymbol{C})-3\right),
    \label{eq:solid_energy}
\end{equation}
where $K$ and $\mu$ denote the bulk and shear moduli, respectively.

The third medium should have a negligible influence on
the mechanical response of the solids prior to contact
and stiffen rapidly as the gap closes. To this end, the strain energy density $W_m$ combines a volumetric barrier term $W_V$ and a Biot strain energy term $W_B$:
\begin{subequations}\label{eq:biot_energy}
    \begin{align}
        W_m(\boldsymbol{F}) &= W_V(\boldsymbol{F}) 
        + W_B(\boldsymbol{F}), \label{eq:third_medium_energy}\\
        W_V(\boldsymbol{F}) &= \frac{\kappa_V}{2}
        \left(J+\frac{1}{J}-2\right), 
        \label{eq:volumetric_energy}\\
        W_B(\boldsymbol{F}) &= \frac{E_m}{2}
        (\boldsymbol{U}-\boldsymbol{I}):
        (\boldsymbol{U}-\boldsymbol{I}).
    \end{align}
\end{subequations}
Here, $\kappa_V$ and $E_m$ are the stiffness parameters 
associated with the volumetric barrier and Biot strain 
energy, respectively. The latter is defined as $E_m=\gamma_E E_{\mathrm{char}}$, where $\gamma_E$ is a dimensionless scaling parameter and $E_{\mathrm{char}}=9K\mu/(3K+\mu)$ is the characteristic modulus of the solid material. The parameters $\kappa_V>0$ and $\gamma_E>0$ can be adjusted independently to achieve a physically reasonable contact response while minimizing the influence of the third medium on the solids prior to contact.

\subsection{Incremental rotation regularization}
\label{sec:Regularization term}

To suppress excessive element distortion in the third medium,
we introduce a regularization term that penalizes spatial
variations in incremental rotations within each element.
The formulation involves only first-order spatial derivatives
of the displacement field and requires no additional degrees
of freedom.

Let $\boldsymbol{u}_k$ and $\boldsymbol{u}_{k+1}$ denote
the displacement fields at the previous converged load step
and the current load step, respectively.
The displacement increment and its gradient with respect
to the reference configuration are defined as
\begin{equation}
    \Delta\boldsymbol{u}
    = \boldsymbol{u}_{k+1}-\boldsymbol{u}_k,
    \qquad
    \nabla_{\boldsymbol{X}}\Delta\boldsymbol{u}
    = \boldsymbol{F}_{k+1}-\boldsymbol{F}_k.
    \label{eq:incremental_kinematics}
\end{equation}

The incremental displacement gradient is decomposed
into symmetric and skew-symmetric parts as
\begin{equation}
    \nabla_{\boldsymbol{X}}\Delta\boldsymbol{u}
    = \operatorname{sym}
    (\nabla_{\boldsymbol{X}}\Delta\boldsymbol{u})
    + \operatorname{skw}
    (\nabla_{\boldsymbol{X}}\Delta\boldsymbol{u}),
    \label{eq:incremental_gradient_decomposition}
\end{equation}
where $\operatorname{sym}(\cdot)$ and
$\operatorname{skw}(\cdot)$ denote the symmetric and
skew-symmetric parts of a tensor, respectively.
The linearized incremental rotation vector is defined
as the axial vector of the skew-symmetric part:
\begin{equation}
    \Delta\boldsymbol{\theta}
    = \operatorname{axl}
    \left[
    \operatorname{skw}
    (\nabla_{\boldsymbol{X}}\Delta\boldsymbol{u})
    \right]
    = \frac{1}{2}\operatorname{curl}_{\boldsymbol{X}}
    \Delta\boldsymbol{u},
    \label{eq:incremental_rotation}
\end{equation}
where $\operatorname{axl}(\cdot)$ maps a skew-symmetric
tensor to its corresponding axial vector.

Inspired by the element-wise averaging concept of
Faltus et al.~\cite{faltus2026deformation}, we penalize
variations in incremental rotations rather than their
absolute magnitudes. For each element $e$ in the third
medium, the representative incremental rotation is
evaluated at the center of the parent element:
\begin{equation}
    \overline{\Delta\boldsymbol{\theta}}^{\,e}
    = \left.
    \Delta\boldsymbol{\theta}^{e}(\boldsymbol{\xi})
    \right|_{\boldsymbol{\xi}=\boldsymbol{\xi}_c},
    \label{eq:representative_rotation}
\end{equation}
where $\boldsymbol{\xi}$ denotes the local parametric
coordinates and $\boldsymbol{\xi}_c$ is the center of
the parent element. The element regularization potential
is then defined as
\begin{equation}
    \Pi_{\mathrm{reg}}^{e}
    = \frac{\kappa_R}{2}
    \int_{\Omega_m^{e}}
    \left\|
    \Delta\boldsymbol{\theta}^{e}
    - \overline{\Delta\boldsymbol{\theta}}^{\,e}
    \right\|^2
    \,\mathrm{d}V,
    \label{eq:element_regularization}
\end{equation}
where $\kappa_R\geq 0$ is the regularization parameter
and $\Omega_m^e$ denotes the reference domain of element $e$.
The regularization potential introduced in
Eq.~\eqref{eq:total_potential} is obtained by summing
the element contributions:
\begin{equation}
    \Pi_{\mathrm{reg}}
    = \sum_{e\in\mathcal{E}_m}\Pi_{\mathrm{reg}}^{e},
    \label{eq:total_regularization}
\end{equation}
where $\mathcal{E}_m$ denotes the set of third medium
elements.

By construction, the regularization potential vanishes
for uniform incremental rotations within each element
and does not directly penalize the symmetric part of
the incremental displacement gradient. Moreover,
for a fixed reference mesh and regularization parameter,
the potential is quadratic in the displacement increment.

\section{Variational formulation and finite element discretization} 
\label{sec: Variational formulation}
Based on the energy formulation in Sec.~\ref{sec:weak form},
we derive the variational equations, their finite element
discretization, and consistent linearization.

\subsection{Variational formulation}
Let $\Omega_0$ denote the reference domain comprising
the two solid bodies $\Omega_0^i$ ($i=1,2$) and the third
medium $\Omega_m$. The admissible displacement and virtual
displacement spaces are defined as
\begin{subequations}
\label{eq:function_spaces}
\begin{equation}
    \mathcal{U} = \left\{
        \boldsymbol{u} : \Omega_0 \to \mathbb{R}^d
        \,\middle|\,
        \boldsymbol{u} \in [H^1(\Omega_0)]^d,\,
        \boldsymbol{u} = \overline{\boldsymbol{u}}
        \quad \text{on } \Gamma_{D,0}
    \right\},
\end{equation}
\begin{equation}
    \mathcal{V} = \left\{
        \delta\boldsymbol{u} : \Omega_0 \to \mathbb{R}^d
        \,\middle|\,
        \delta\boldsymbol{u} \in [H^1(\Omega_0)]^d,\,
        \delta\boldsymbol{u} = \boldsymbol{0}
        \quad \text{on } \Gamma_{D,0}
    \right\},
\end{equation}
\end{subequations}
where $d$ denotes the spatial dimension, and
$\overline{\boldsymbol{u}}$ is the prescribed displacement
on the Dirichlet boundary $\Gamma_{D,0}$. $H^1(\Omega_0)$ denotes the Sobolev space~\cite{haslinger1981contact} of functions whose values and first derivatives are square-integrable over the reference domain $\Omega_0$.

The equilibrium of the system is governed by the stationarity
of the total potential energy defined in
Eq.~\eqref{eq:total_potential}. The variational problem
consists of finding $\boldsymbol{u}\in\mathcal{U}$ such that,
for all $\delta\boldsymbol{u}\in\mathcal{V}$,
\begin{equation}
    \delta\Pi(\boldsymbol{u};\delta\boldsymbol{u})=
    \delta\Pi_{\mathrm{internal}}-\delta\Pi_{\mathrm{external}}+
    \delta\Pi_{\mathrm{reg}}= 0.
    \label{eq:variational_form}
\end{equation}
The first variation of the internal potential energy
is given by, with $\delta\boldsymbol{F} = \nabla_{\boldsymbol{X}}\delta\boldsymbol{u}$,
\begin{equation}
    \delta\Pi_{\mathrm{internal}}
    = \sum_{i=1}^{2} \int_{\Omega_0^i}
    \boldsymbol{P}_s : \nabla_{\boldsymbol{X}}\delta\boldsymbol{u} \, \mathrm{d}V
    + \int_{\Omega_m}
    \boldsymbol{P}_m : \nabla_{\boldsymbol{X}}\delta\boldsymbol{u} \, \mathrm{d}V,
    \label{eq:variation_internal}
\end{equation}
where $\boldsymbol{P}_s = \partial W_s / \partial\boldsymbol{F}$
and $\boldsymbol{P}_m = \partial W_m / \partial\boldsymbol{F}$
are the first Piola--Kirchhoff stress tensors of the solid
material and the third medium, respectively. For deformation-independent external loads, the variation of the external load potential is given by
\begin{equation}
    \delta\Pi_{\mathrm{external}}=\sum_{i=1}^{2}
    \left(
        \int_{\Omega_0^i}
        \boldsymbol{b}_0^i \cdot
        \delta\boldsymbol{u}
        \, \mathrm{d}V+
        \int_{\Gamma_{N,0}^i}
        \overline{\boldsymbol{t}}_0^i
        \cdot \delta\boldsymbol{u}
        \, \mathrm{d}A
    \right).
    \label{eq:variation_external}
\end{equation}
The regularization potential is defined element-wise
and evaluated within the finite element approximation.
With the displacement from the previous converged load step 
held fixed, the first variation of the regularization 
potential is given by
\begin{equation}
    \delta\Pi_{\mathrm{reg}}
    = \sum_{e\in\mathcal{E}_m} \kappa_R \int_{\Omega_m^e}
    \left(
        \Delta\boldsymbol{\theta}^{e}
        - \overline{\Delta\boldsymbol{\theta}}^{\,e}
    \right)\cdot
    \left(
        \delta\Delta\boldsymbol{\theta}^{e}
        - \delta\overline{\Delta\boldsymbol{\theta}}^{\,e}
    \right)
    \,\mathrm{d}V,
    \label{eq:variation_regularization}
\end{equation}
where, following Eq.~\eqref{eq:incremental_rotation},
the variation of the incremental rotation (with $\delta\Delta\boldsymbol{u}=\delta\boldsymbol{u}$) is given by
\begin{equation}
    \delta\Delta\boldsymbol{\theta}
    = \frac{1}{2}\operatorname{curl}_{\boldsymbol{X}}
    \delta\boldsymbol{u}.
    \label{eq:variation_incremental_rotation}
\end{equation}

\subsection{Finite element discretization}\label{discretization}
The displacement and virtual displacement fields are
approximated in conforming finite-dimensional spaces
$\mathcal{U}_h \subset \mathcal{U}$ and
$\mathcal{V}_h \subset \mathcal{V}$ using the same set of
shape functions. The discretized fields and their gradients
are expressed as
\begin{subequations}\label{eq:interpolation}
\begin{equation}
    \boldsymbol{u}_h(\boldsymbol{X})
    = \sum_{A=1}^{n} N_A(\boldsymbol{X}) \, \boldsymbol{d}_A,
    \quad
    \nabla_{\boldsymbol{X}}\boldsymbol{u}_h(\boldsymbol{X})
    = \sum_{A=1}^{n} \boldsymbol{d}_A \otimes
    \nabla_{\boldsymbol{X}} N_A(\boldsymbol{X}),
\end{equation}
\begin{equation}
    \delta\boldsymbol{u}_h(\boldsymbol{X})
    = \sum_{A=1}^{n} N_A(\boldsymbol{X}) \, \delta\boldsymbol{d}_A,
    \quad
    \nabla_{\boldsymbol{X}}\delta\boldsymbol{u}_h(\boldsymbol{X})
    = \sum_{A=1}^{n} \delta\boldsymbol{d}_A \otimes
    \nabla_{\boldsymbol{X}} N_A(\boldsymbol{X}),
\end{equation}
\end{subequations}
where $N_A(\boldsymbol{X})$ denotes the shape function
associated with node $A$ in the reference configuration,
$\boldsymbol{d}_A$ and $\delta\boldsymbol{d}_A$ are the
corresponding nodal displacement and virtual displacement
vectors, respectively, and $n$ is the total number of
nodes in the discretized domain. Substituting Eq.~\eqref{eq:interpolation} into
Eq.~\eqref{eq:variational_form} yields the discrete
variational equations. The internal and external
contributions follow standard finite element procedures,
while the discretization of the regularization potential
is detailed below. 

For an element $e$ within the third medium, let
$\Delta\boldsymbol{d}^e = \boldsymbol{d}_{k+1}^e - \boldsymbol{d}_k^e$
denote the vector of nodal displacement increments.
Following Eqs.~\eqref{eq:incremental_rotation} and \eqref{eq:interpolation}, the incremental rotation
field within the element can be expressed as
\begin{equation}
    \Delta\boldsymbol{\theta}_h^e(\boldsymbol{X})
    = \frac{1}{2}\sum_{A=1}^{n_e}
    \nabla_{\boldsymbol{X}}N_A(\boldsymbol{X})
    \times \Delta\boldsymbol{d}_A^e
    = \boldsymbol{B}_{\theta}^e(\boldsymbol{X})
    \Delta\boldsymbol{d}^e,
    \label{eq:discrete_incremental_rotation}
\end{equation}
where $n_e$ denotes the number of nodes in element $e$,
$\Delta\boldsymbol{d}_A^e$ is the displacement increment
at local node $A$, and $\boldsymbol{B}_{\theta}^e$
is the element incremental rotation matrix. For three-dimensional problems, $\boldsymbol{B}_{\theta}^e
\in \mathbb{R}^{3\times 3n_e}$ takes the form
\begin{equation}
    \boldsymbol{B}_{\theta}^e
    = \begin{bmatrix}
        \boldsymbol{B}_{\theta,1} & \cdots & \boldsymbol{B}_{\theta,n_e}
    \end{bmatrix},
    \qquad
    \boldsymbol{B}_{\theta,A}
    = \frac{1}{2}
    \begin{bmatrix}
        0 & -N_{A,Z} & N_{A,Y} \\
        N_{A,Z} & 0 & -N_{A,X} \\
        -N_{A,Y} & N_{A,X} & 0
    \end{bmatrix},
    \label{eq:rotation_matrix}
\end{equation}
where $N_{A,X}$, $N_{A,Y}$, and $N_{A,Z}$ denote the
derivatives of $N_A$ with respect to the reference coordinates.
This construction involves only first-order derivatives
of the shape functions and requires no additional degrees
of freedom. The incremental rotation difference in
Eq.~\eqref{eq:element_regularization} can then be
expressed at quadrature point $g$ as
\begin{equation}
    \Delta\boldsymbol{\theta}_{h,g}^e
    - \overline{\Delta\boldsymbol{\theta}}_h^{\,e}
    = \boldsymbol{A}_g^e \Delta\boldsymbol{d}^e.
    \label{eq:discrete_rotation_difference}
\end{equation}
where $\boldsymbol{A}_g^e = \boldsymbol{B}_{\theta,g}^e
- \overline{\boldsymbol{B}}_{\theta}^e$, with
$\boldsymbol{B}_{\theta,g}^e$ and
$\overline{\boldsymbol{B}}_{\theta}^e$ evaluated at
quadrature point $g$ and the element center, respectively. The element-level regularization potential can then be
expressed as
\begin{equation}
    \Pi_{\mathrm{reg},h}^e
    = \frac{\kappa_R}{2} \sum_{g=1}^{n_g} w_g J_{0g}^e
    \left\| \boldsymbol{A}_g^e \Delta\boldsymbol{d}^e \right\|^2
    = \frac{1}{2} (\Delta\boldsymbol{d}^e)^{\mathrm{T}}
    \boldsymbol{K}_{\mathrm{reg}}^e \Delta\boldsymbol{d}^e,
    \label{eq:discrete_regularization_potential}
\end{equation}
with
\begin{equation}
    \boldsymbol{K}_{\mathrm{reg}}^e
    = \kappa_R \sum_{g=1}^{n_g} w_g J_{0g}^e
    (\boldsymbol{A}_g^e)^{\mathrm{T}} \boldsymbol{A}_g^e,
    \label{eq:regularization_matrix}
\end{equation}
where $n_g$ is the number of quadrature points, $w_g$ is
the quadrature weight, and $J_{0g}^e$ is the determinant
of the reference isoparametric mapping Jacobian. $\boldsymbol{K}_{\mathrm{reg}}^e$ is symmetric positive
semidefinite.

\subsection{Residual and consistent linearization}
The spatially discretized variational problem leads to
the following nonlinear equilibrium equation:
\begin{equation}
    \boldsymbol{r}(\boldsymbol{d})
    = \boldsymbol{r}_{\mathrm{internal}}
    - \boldsymbol{r}_{\mathrm{external}}
    + \boldsymbol{r}_{\mathrm{reg}}
    = \boldsymbol{0},
    \label{eq:global_residual}
\end{equation}
where $\boldsymbol{d}$ is the global nodal displacement
vector. The corresponding consistent tangent matrix is
defined as
\begin{equation}
    \boldsymbol{K}
    = \frac{\partial\boldsymbol{r}}{\partial\boldsymbol{d}}.
    \label{eq:consistent_tangent}
\end{equation}

From Eq.~\eqref{eq:discrete_regularization_potential},
the element regularization residual and its consistent
linearization follow directly as
\begin{equation}
    \boldsymbol{r}_{\mathrm{reg}}^e
    = \frac{\partial\Pi_{\mathrm{reg},h}^e}
    {\partial\boldsymbol{d}_{k+1}^e}
    = \boldsymbol{K}_{\mathrm{reg}}^e\Delta\boldsymbol{d}^e,
    \qquad
    \frac{\partial\boldsymbol{r}_{\mathrm{reg}}^e}
    {\partial\boldsymbol{d}_{k+1}^e}
    = \boldsymbol{K}_{\mathrm{reg}}^e.
    \label{eq:regularization_residual_tangent}
\end{equation}
Thus, for a fixed reference mesh and regularization
parameter, the regularization yields a constant tangent
contribution that can be precomputed and reused.

The nonlinear equilibrium equations are solved using
the Newton-Raphson method within the JAX-FEM
framework~\cite{xue2023jax}, with the consistent tangent matrix
computed via automatic differentiation provided by JAX~\cite{jax2018github}.

\section{Numerical examples}
\label{Sec:examples}

In this section, we demonstrate the accuracy and efficacy of the proposed third medium model on three benchmark and test problems: a contact patch test inspired by Crisfield et al.~\cite{Crisfield} (Sec.~\ref{Sec:example:Patch test}), a self-contact C-shaped box (Sec.~\ref{Sec:example:C–shaped box}), and a self-contact closed box adapted from ~\cite{faltus2026deformation} (Sec.~\ref{Sec:example:closed box}). We then proceed to two more challenging examples: a three-dimensional contact problem involving complex deformation (Sec.~\ref{Sec:example:large})  and a contact-driven topology optimization problem (Sec.~\ref{Sec:example:TO}). In the following 2D examples, the simulations are performed under the plane strain assumption using bilinear four-node quadrilateral finite elements with the second-order Gauss-Lobatto integration rule. Unless stated otherwise, the bulk material follows the compressible 
neo-Hookean model in Eq.~\eqref{eq:solid_energy}, with bulk and shear moduli of 
$K = 40$ Pa and $G = 20$ Pa, respectively.

\subsection{Contact patch test}
\label{Sec:example:Patch test}
\begin{figure}[H] \centering
{\includegraphics[width=0.8\textwidth]{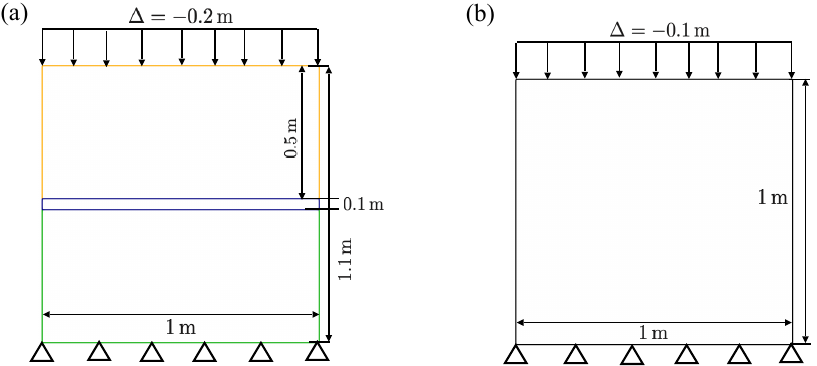}}
    \caption{Geometry and boundary conditions of the contact patch test: (a) third-medium contact model; (b) contact-free reference model.} \label{fig:1}
\end{figure}

To assess the ability of the proposed contact model to accurately 
transmit contact tractions across an interface, we consider the contact patch test described by Crisfield~\cite{Crisfield}. As illustrated in Fig.~\ref{fig:1}(a), 
a $1\,\mathrm{m} \times 1\,\mathrm{m}$ elastic block is divided 
into two bodies by a horizontal contact interface. The bottom surface of the lower block is fixed, and the top surface of the upper block is uniformly pressed downwards with a prescribed vertical displacement $\Delta=-0.2~\mathrm{m}$. Theoretically, a uniform stress state is generated in both blocks under plane strain conditions:
\begin{equation}\label{eq_patch}
\sigma_x = \tau_{xy} = 0 \quad \sigma_y = \frac{E}{1 - \nu^2} \Delta \quad \sigma_z = \nu \sigma_y.
\end{equation}
A contact formulation is expected to reproduce this uniform stress state independently of the interface discretization. While most conventional contact formulations satisfy this 
requirement for matching meshes, certain discretization schemes, 
such as the standard node-to-surface formulation, may fail to do 
so for non-matching meshes, resulting in spurious pressure 
oscillations along the contact interface~\cite{taylor1991patch}.

To assess whether the proposed third medium model satisfies 
the same requirement, the original patch test is slightly 
modified by introducing an initial gap of $0.1\,\mathrm{m}$ 
between the two elastic blocks to accommodate the third medium, 
as shown in Fig.~\ref{fig:1}. The parameters of the third medium used in this simulation are $\gamma_E=\kappa_V= 10^{-6} $ and $\kappa_R=100$ in Eq.~\eqref{eq:biot_energy}. The patch test is performed with both matching 
and non-matching interface meshes to assess the accuracy of 
contact pressure transmission. Given the finite-strain 
hyperelastic material model, the reference solution is obtained 
numerically from an equivalent elastic block without a contact 
interface (see Fig.~\ref{fig:1}(b)), rather than from small-strain 
analytical solutions. 

\begin{figure}[H] \centering
    \subfigure[]
    {\includegraphics[width=0.48\textwidth]{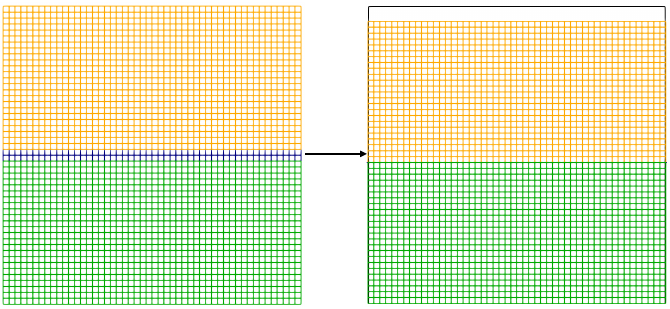}\label{fig:2.1}}
    \hspace{0.02\textwidth}
    \subfigure[]
    {\includegraphics[width=0.48\textwidth]{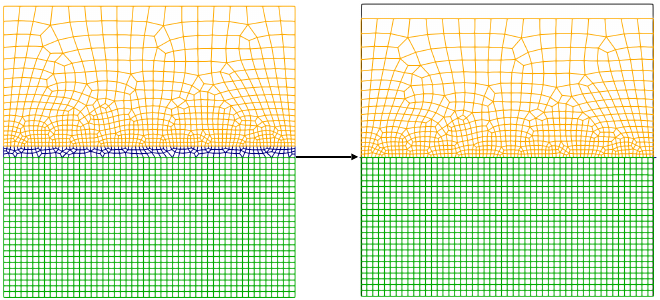}\label{fig:2.2}}
    \caption{Initial and deformed configurations of the third medium 
contact patch test under a uniform displacement prescribed 
along the top boundary: (a) matching interface meshes; 
(b) non-matching interface meshes. (The third medium is shown in blue.)} \label{fig:2}
\end{figure}

\begin{figure}[H] \centering
    {\includegraphics[width=0.7\textwidth]{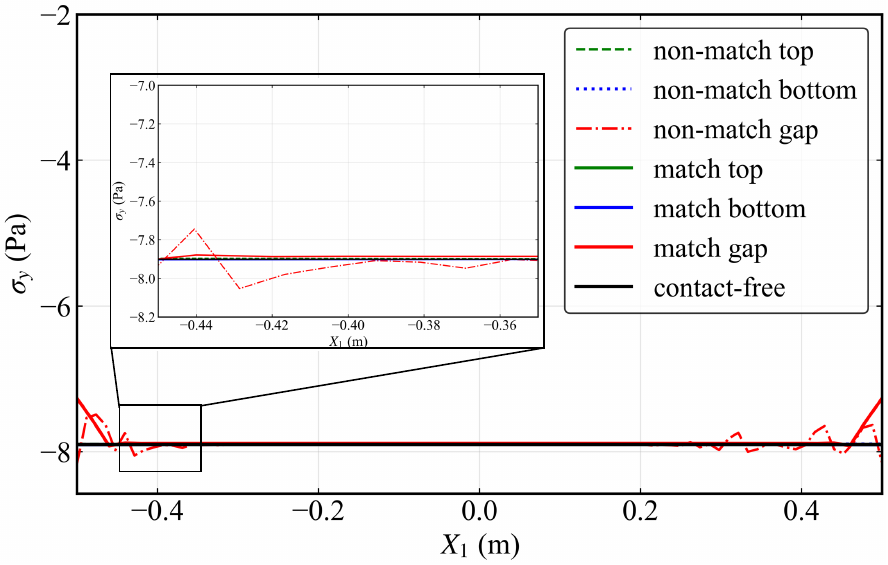}}
    \caption{Comparison of the vertical stress $\sigma_y$ distributions 
along the top and bottom boundaries and the contact interface 
with the contact-free reference solution for both matching 
and non-matching interface meshes.} \label{fig:3}
\end{figure}

Fig.~\ref{fig:2}\subref{fig:2.1} and \subref{fig:2.2} show the initial meshes and corresponding 
deformed configurations for the matching and non-matching mesh 
cases, respectively. The distributions of the stress $\sigma_y$ 
along the top and bottom boundaries and the contact interface 
are compared with the contact-free reference solution in 
Fig.~\ref{fig:3}. For both mesh configurations, the numerical 
results closely agree with the uniform stress distribution of 
the reference solution, indicating that the proposed third 
medium formulation passes the contact patch test in both cases. 
Nevertheless, local stress oscillations are observed near both 
ends of the contact interface, particularly for the non-matching 
mesh, as shown in the enlarged view of Fig.~\ref{fig:3}. 
These oscillations may arise from free-edge effects and local 
mesh distortion in the highly compressed third medium, but 
have a limited effect on the overall uniformity of stress transmission. Overall, these results confirm the ability of the proposed third medium formulation to accurately transmit contact 
tractions for both matching and non-matching interface meshes.

\subsection{Self–contacting C–shaped box}
\label{Sec:example:C–shaped box}
\begin{figure}[H] \centering
    \subfigure[]
    {\includegraphics[width=0.46\textwidth]{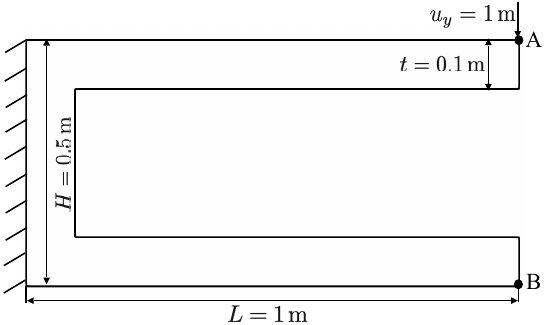}\label{fig:4.1}}
    \hspace{0.02\textwidth}
    \subfigure[]
    {\includegraphics[width=0.46\textwidth]{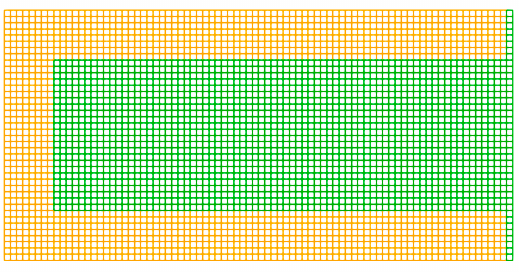}\label{fig:4.2}}
    \caption{Self-contact within a 2D C-shaped box: 
    (a) geometry, boundary conditions, and third medium; (b) finite element mesh.}
    \label{fig:4}
\end{figure}

The classical C-shaped benchmark introduced by 
Bluhm et al.~\cite{Bluhm2021} is adopted to examine the numerical 
behavior of the proposed third medium formulation during 
the contact process. The geometry
model and boundary conditions are illustrated in Fig.~\ref{fig:4}\subref{fig:4.1}. The C-box has a width of $L= 1.0\,\mathrm{m}$, a height of $H = L/2$ and a constant thickness of $t = 0.1\,\mathrm{m}$. The box is fixed on the left side and subjected to a prescribed displacement of $u_y = 1\,\mathrm{m}$ at $(X_1, X_2) = (1, 0.5)$, with the third medium filling its open interior and one additional void layer included to minimize boundary effects on contact modeling. During the loading process, the upper cantilever rotates towards the lower one, inducing intense localized compression and substantial shear deformation in the third medium. 

To assess the computational performance of the proposed third medium element formulation, we compare the proposed incremental rotation regularization ($\overline{\Delta\theta}$) with the deformation gradient averaging regularization ($\bar{F}$) proposed by Faltus et al.~\cite{faltus2026deformation}, using first-order finite elements at different mesh resolutions. The regularization parameters $\kappa$ of both schemes are tuned to achieve comparable displacement responses at contact initiation, with the coefficients scaling as $1/h^2$, where $h$ denotes the characteristic element size. The third medium parameters are set to $\gamma_e = 10^{-6}$ and $\gamma_c = 10^{-5}$ for the deformation gradient averaging scheme, and $\kappa_V = \gamma_E = 10^{-5}$ for the proposed incremental rotation scheme. Table~\ref{tab:mesh_performance} reports the computational statistics for a prescribed displacement of $u_y = 1\,\mathrm{m}$, with all simulations performed on the same machine. Both regularization schemes successfully complete the prescribed loading process at all mesh resolutions. Differences in computational time are accompanied by variations in the number of load increments and the average number of Newton iterations per increment, reflecting the numerical behavior of the two formulations under the considered computational settings.

\begin{table}[htbp]
    \centering
    \caption{Comparison of the computational performance of the incremental rotation $\overline{\Delta\theta}$ and deformation averaging $\bar{F}$ regularization schemes for the C-shaped benchmark at different mesh resolutions.}
    \label{tab:mesh_performance}
    \renewcommand{\arraystretch}{1.25}
    \setlength{\tabcolsep}{6pt}

    \begin{tabular*}{\textwidth}{
        @{\extracolsep{\fill}}cccccccc@{}
    }
        \toprule
        \toprule
        Mesh
        & \makecell{Number\\of DOFs}
        & Approach
        & \makecell{Number\\of steps}
        & \makecell{Total\\time (s)}
        & \makecell{Time/step\\(ms)}
        & \makecell{Total\\iters}
        & \makecell{Iters/\\step} \\
        \midrule
        \multirow{2}{*}{Coarse}
        & \multirow{2}{*}{506}
        & $\overline{\Delta\theta}$ reg. & 139 & 18.76 & 135.00 & 452 & 3.252 \\
        & & $\bar{F}$ reg. & 249 & 23.78 & 95.51 & 898 & 3.606 \\
        \midrule
        \multirow{2}{*}{Medium}
        & \multirow{2}{*}{1806}
        & $\overline{\Delta\theta}$ reg. & 139 & 42.43 & 305.30 & 424 & 3.050 \\
        & & $\bar{F}$ reg. & 277 & 63.48 & 229.20 & 1193 & 4.306 \\
        \midrule
        \multirow{2}{*}{Fine}
        & \multirow{2}{*}{6806}
        & $\overline{\Delta\theta}$ reg. & 203 & 159.43 & 785.37 & 551 & 2.714 \\
        & & $\bar{F}$ reg. & 427 & 306.49 & 717.79 & 2453 & 5.740 \\
        \bottomrule
        \bottomrule
    \end{tabular*}
\end{table}

\begin{figure}[H] \centering
    \subfigure[]
    {\includegraphics[width=0.44\textwidth]{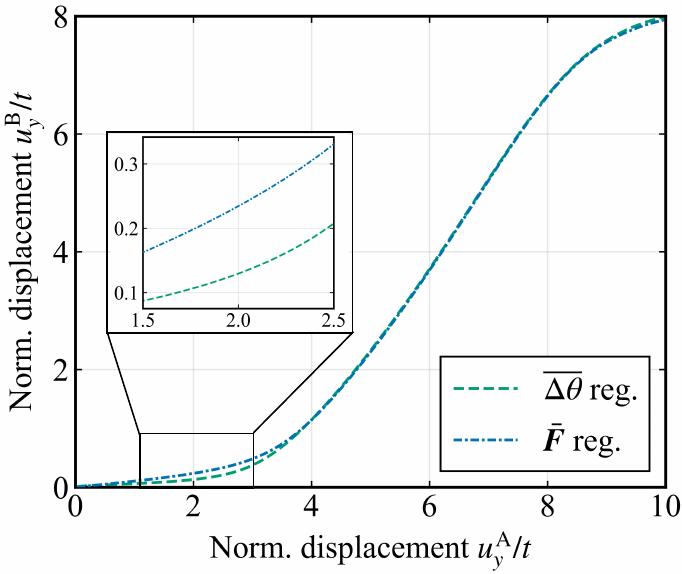}\label{fig:5.1}}
    \hspace{0.02\textwidth}
    \subfigure[]
    {\includegraphics[width=0.5\textwidth]{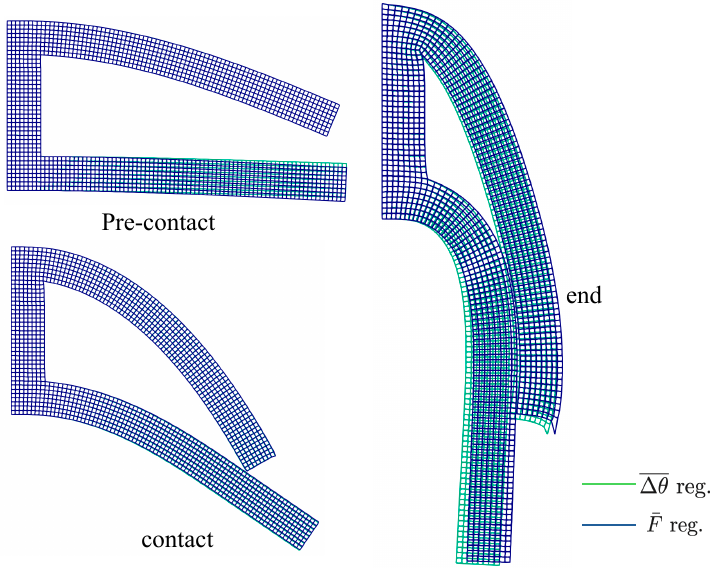}\label{fig:5.2}}
    \caption{Comparison of incremental rotation ($\overline{\Delta\theta}$) and deformation averaging ($\bar{F}$) regularization for the C-shaped benchmark: (a) displacement-displacement curves; (b) deformed configurations at different loading stages.}
    \label{fig:5}
\end{figure}

In addition to computational performance, we compare the deformation and contact responses of the two schemes. Fig.~\ref{fig:5}\subref{fig:5.1} presents the relationship between the vertical displacements at points A and B, whose locations are indicated in Fig.~\ref{fig:4}\subref{fig:4.1}, while Fig.~\ref{fig:5}\subref{fig:5.2}  illustrates the corresponding deformed configurations at different stages of loading. As highlighted in the inset of Fig. 6(a), both schemes exhibit similar pre-contact behavior, with a slightly smaller displacement at point B observed for the incremental rotation scheme ($\overline{\Delta\theta}$ reg.). This difference is also reflected in the pre-contact configurations shown in Fig.~\ref{fig:5}\subref{fig:5.2}. After contact initiation, the displacement responses of both schemes are in close agreement, with a slight difference in the output displacement at the end of loading, as illustrated by the final deformed configurations in Fig.~\ref{fig:5}\subref{fig:5.2}. Overall, both regularization schemes yield comparable deformation and contact responses throughout the loading process.

\begin{figure}[H] \centering
    \subfigure[]
    {\includegraphics[width=0.45\textwidth]{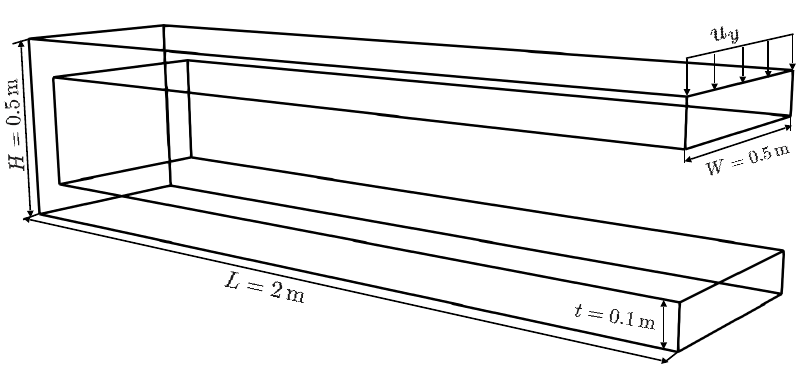}\label{fig:6.1}}
    \hspace{0.02\textwidth}
    \subfigure[]
    {\includegraphics[width=0.45\textwidth]{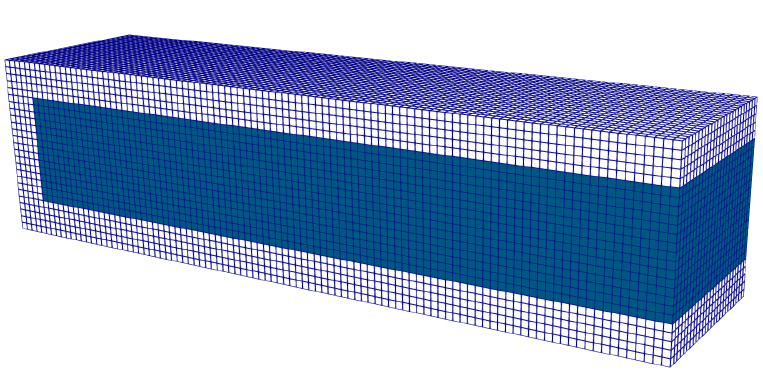}\label{fig:6.2}}
    \caption{Self-contact within a 3D C-shaped box: 
    (a) geometry, boundary conditions, and third medium; (b) finite element mesh.}
    \label{fig:6}
\end{figure}

\begin{figure}[H] \centering
    {\includegraphics[width=0.65\textwidth]{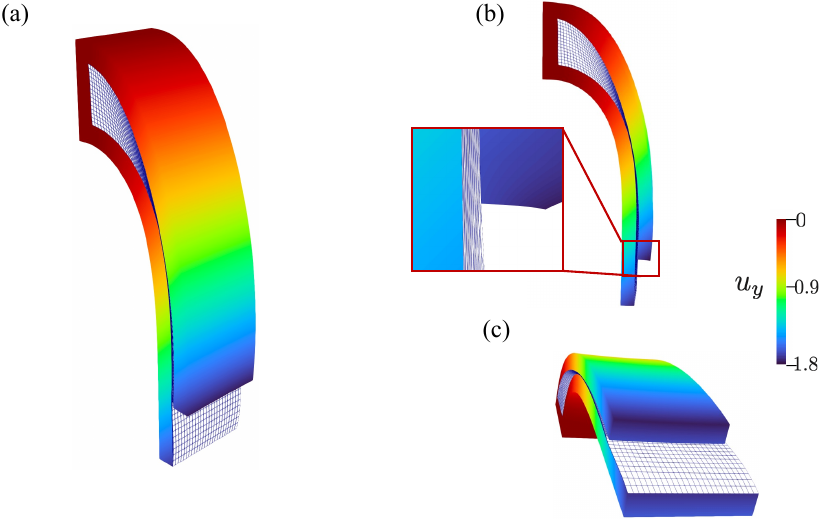}}
        \caption{Deformed configuration of the 3D C-shaped box 
    from three different views (a)-(c), with contours 
    of the vertical displacement field $u_y$.} \label{fig:7}
\end{figure}

We next extend the two-dimensional C-shaped benchmark to 
three dimensions to assess the performance of the proposed 
formulation. Following Wriggers et al.~\cite{Wriggers2025}, the geometry
model and boundary conditions are illustrated in Fig.~\ref{fig:6}\subref{fig:6.1}. 
The box is discretized using $100 \times 25 \times 25$ 
HEX8 elements, as shown in Fig.~\ref{fig:6}\subref{fig:6.2}. A prescribed displacement of $u_y = 1\,\mathrm{m}$ is applied along the entire edge at $(X_1, X_2) = (2, 0.5)$, extending in the $X_3$ direction. Figs.~\ref{fig:7}(a)-(c) show the deformed configuration of 
the entire system from three different viewing angles, 
with the color contours representing the vertical 
displacement field $u_y$. The third medium remains 
within the bounds of the deformed solids, indicating that the 
proposed method works fine in the three-dimensional setting.

\subsection{Self–contacting closed box benchmark}
\label{Sec:example:closed box}
\begin{figure}[H] \centering
    {\includegraphics[width=0.6\textwidth]{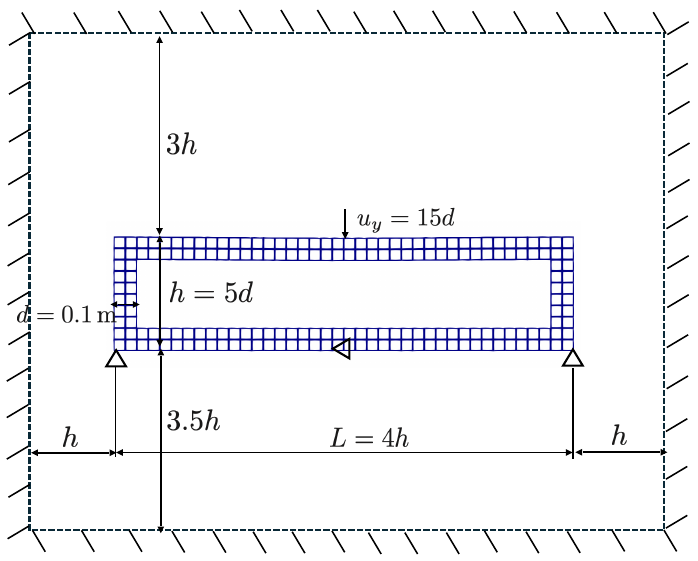}}
    \caption{Geometry and boundary conditions of the closed-box 
benchmark with double self-contact.} \label{fig:8}
\end{figure}

\begin{figure}[H] \centering
    {\includegraphics[width=0.9\textwidth]{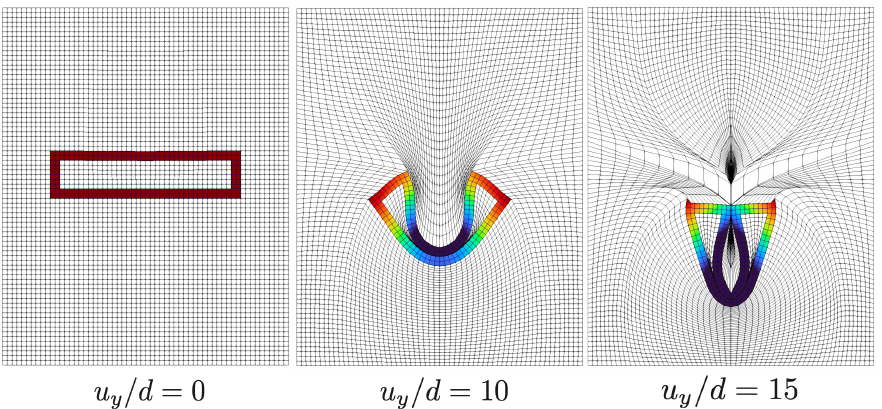}}
    \caption{Deformed configurations of the closed-box benchmark 
with double self-contact at $u_y/d = 0$, $10$, and $15$.} \label{fig:9}
\end{figure}

\begin{figure}[H] \centering
    \subfigure[]
    {\includegraphics[width=0.47\textwidth]{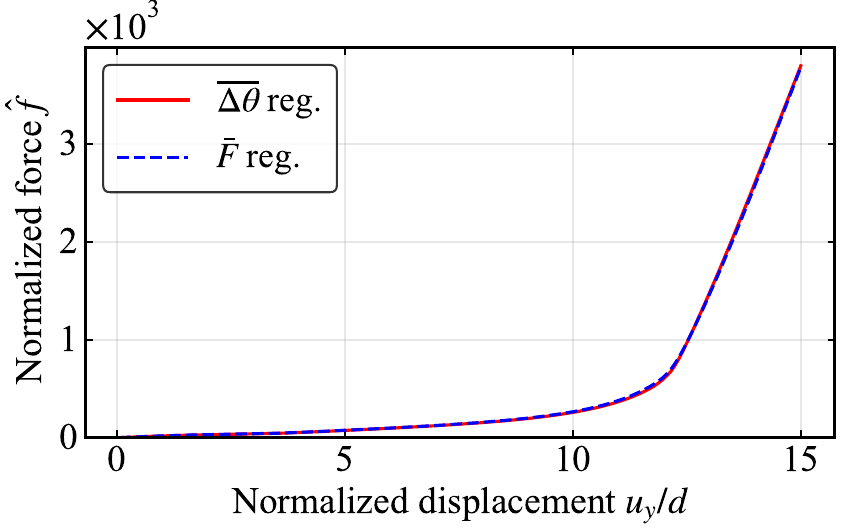}\label{fig:10.1}}
    \hspace{0.02\textwidth}
    \subfigure[]
    {\includegraphics[width=0.47\textwidth]{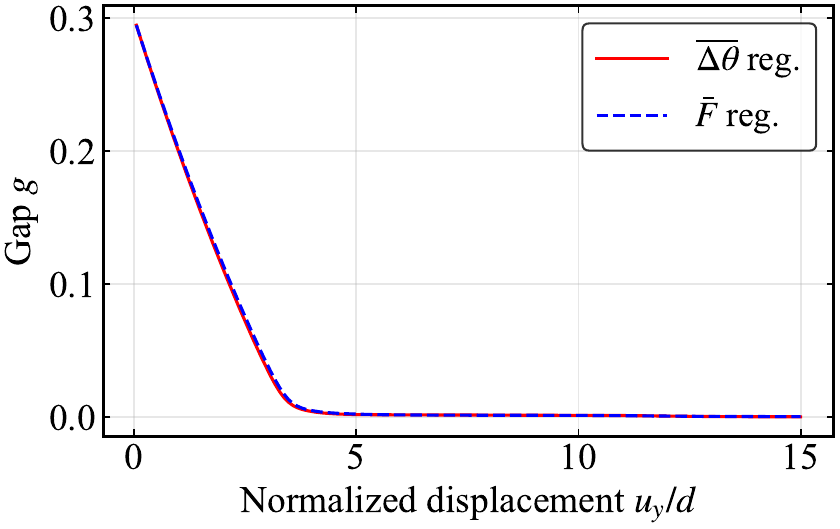}\label{fig:10.2}}
    \caption{Comparison of incremental rotation and deformation averaging regularization for the closed-box benchmark with double self-contact: (a) normalized force-displacement curves; (b) gap-displacement curves.}
    \label{fig:10}
\end{figure}

A closed box with double contact interactions, as depicted in 
Fig.~\ref{fig:8}, is used to assess the regularized TMC formulation 
under symmetric displacement-controlled loading.  The box has a thickness of $d = 0.1\,\mathrm{m}$, as depicted in Fig.~\ref{fig:8}. The box is fixed at the lower left and right corners. A vertical displacement load $u_y= 15d$ is applied at the middle of the top edge of the box. To capture external contact, the box is embedded in a third medium domain that extends sufficiently beyond its boundaries. Fig.~\ref{fig:9} illustrates the deformed configurations obtained with the proposed formulation ($\kappa_V = \gamma_E = 10^{-6}$ and $\kappa_R = 50$) at selected values of the prescribed displacement normalized by $d$. To make a comparison among the aforementioned methods, the normalized reaction forces $\hat{f}$ at the vertical supports connected to the solid and the contact gap $g$ 
are plotted against the normalized prescribed displacement $u_y/d$ 
in Fig.~\ref{fig:10}\subref{fig:10.1} and ~\ref{fig:10}\subref{fig:10.2}, respectively. The normalized reaction force is defined as $\hat{f} = fL^3/(Etd^4)$, where $f$ is the sum of the reaction forces, $E$ is the Young's modulus of the bulk material, $t = 1\,\mathrm{m}$ is the assumed out-of-plane thickness, and $L$ and $d$ are the geometric parameters indicated in 
Fig.~\ref{fig:8}. As shown in Fig.~\ref{fig:10}, the results obtained with 
the proposed incremental rotation scheme are in close agreement 
with those of the deformation averaging scheme.

Subsequently, the influence of the parameters $\kappa_V$ and $\kappa_R$
for the third medium is investigated, with $\gamma_E$ fixed at $10^{-5}$. The gap $g$ between the surfaces of the upper and lower flanges is tested under displacement load $u_y/d=15$. For different parameters, the normalized gap $g/g_0$, where $g_0$ denotes the initial 
gap, is evaluated and compared in Table~\ref{tab:parameter_sensitivity}.  As shown in Table~\ref{tab:parameter_sensitivity}, both 
$\kappa_R$ and $\kappa_V$ influence the residual gap 
and the convergence behavior of the nonlinear solver. 
Reducing $\kappa_V$ generally leads to a smaller residual 
gap, accompanied by an increase in the total number of 
Newton iterations. In contrast, $\kappa_V$ primarily governs the accuracy of gap closure. Reducing $\kappa_V$ generally leads to a smaller residual gap, although at the expense of increased computational effort.

\begin{table}[htbp]
    \centering
    \caption{Dependency of the gap $g$ with respect to parameters
    $\kappa_V$ and $\kappa_R$.}
    \label{tab:parameter_sensitivity}
    \renewcommand{\arraystretch}{1.2}
    \setlength{\tabcolsep}{6pt}

    \begin{tabular*}{\textwidth}{
        @{\extracolsep{\fill}}cccc@{}
    }
        \toprule
        \toprule
        $\kappa_R$ & $\kappa_V$ & $g/g_0$ & Total iterations \\
        \midrule
        
        \multirow{4}{*}{100}
        & $1\times10^{-4}$ & $8.00099\times10^{-3}$ & 417 \\
        & $1\times10^{-5}$ & $2.80145\times10^{-4}$ & 510 \\
        & $1\times10^{-6}$ & $9.48403\times10^{-4}$ & 996 \\
        & $1\times10^{-7}$ & $3.14047\times10^{-4}$ & 3106 \\

        \midrule

        \multirow{4}{*}{10}
        & $1\times10^{-4}$ & $7.96408\times10^{-3}$ & 473 \\
        & $1\times10^{-5}$ & $2.84162\times10^{-4}$ & 572 \\
        & $1\times10^{-6}$ & $5.77658\times10^{-4}$ & 1068 \\
        & $1\times10^{-7}$ & $3.15095\times10^{-5}$ & 2985 \\

        \midrule

        \multirow{4}{*}{1}
        & $1\times10^{-4}$ & $7.94791\times10^{-3}$ & 541 \\
        & $1\times10^{-5}$ & $2.83537\times10^{-4}$ & 1010 \\
        & $1\times10^{-6}$ & $5.77986\times10^{-4}$ & 2059 \\
        & $1\times10^{-7}$ & $6.85284\times10^{-4}$ & 5430 \\

        \bottomrule
        \bottomrule
    \end{tabular*}
\end{table}

\subsection{Contact between multiple 3D columns}
\label{Sec:example:large}
\begin{figure}[H] \centering
    {\includegraphics[width=0.65\textwidth]{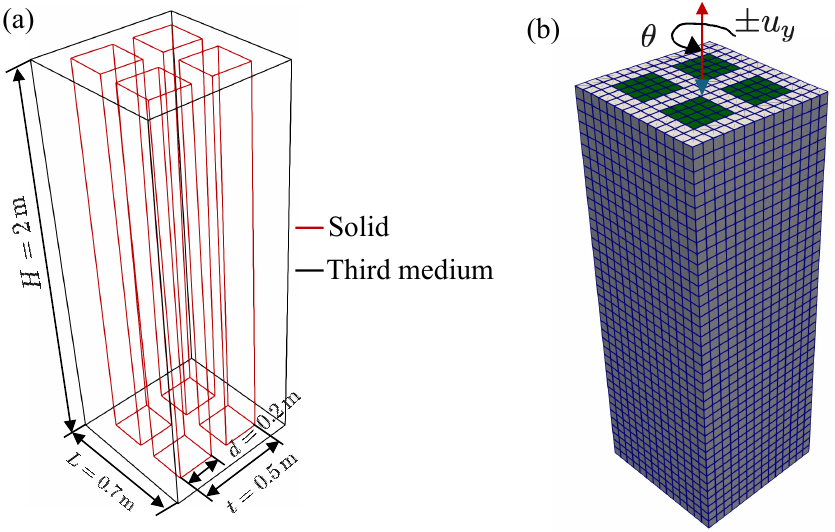}}
    \caption{Contact between multiple 3D columns under combined loading:
     (a) geometry and dimensions;
     (b) finite element discretization and loading conditions.} \label{fig:11}
\end{figure}

In this example, we investigate contact between multiple
three-dimensional columns subjected to combined torsional
and axial loading. The geometry and boundary conditions
are illustrated in Fig.~\ref{fig:11}(a). To account for potential contact between free surfaces, the third medium domain is extended beyond the solids 
by adding a layer of thickness $0.1\,\mathrm{m}$ on both the front and 
back sides, as shown in Fig.~\ref{fig:11}(b). The bottom surfaces of the columns are fixed, while the top surfaces are first rotated to a prescribed angle $\theta$ and subsequently subjected to axial tension or compression, with the rotation angle held constant during axial loading.

\begin{figure}[H] \centering
    {\includegraphics[width=0.9\textwidth]{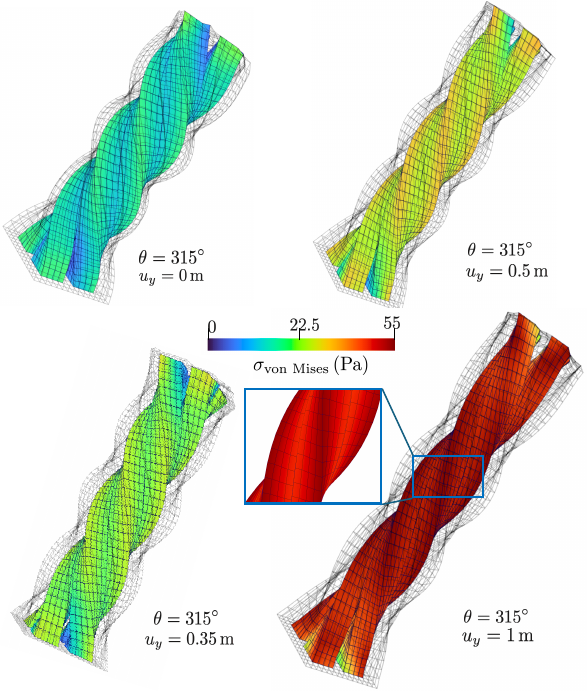}}
    \caption{Deformed configurations of multiple 3D columns 
    under combined torsional and tensile loading, with 
    von Mises stress contours at selected loading stages.} \label{fig:12}
\end{figure}

\begin{figure}[H]
    \centering
    \subfigure[]
    {\includegraphics[width=0.48\textwidth]
    {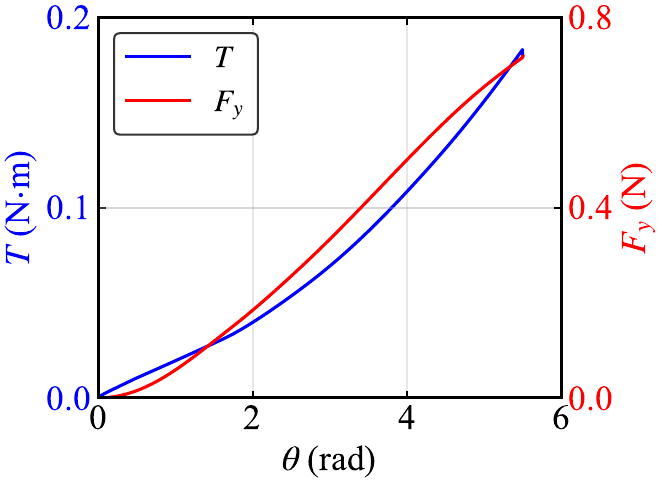}\label{fig:12.1.1}}
    \hfill
    \subfigure[]
    {\includegraphics[width=0.48\textwidth]
    {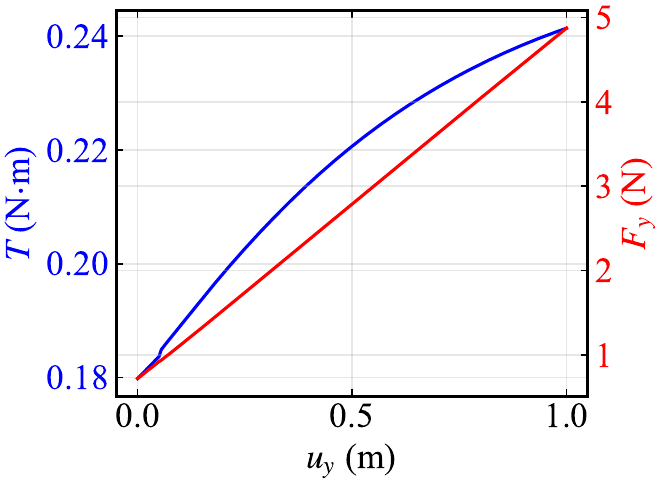}\label{fig:12.1.2}}
    \caption{Evolution of reaction torque $T$ and axial 
    reaction force $F_y$ under combined torsional and 
    tensile loading: (a) rotational loading; 
    (b) tensile loading.}
    \label{fig:12.1}
\end{figure}

\begin{figure}[H] \centering
    {\includegraphics[width=0.9\textwidth]{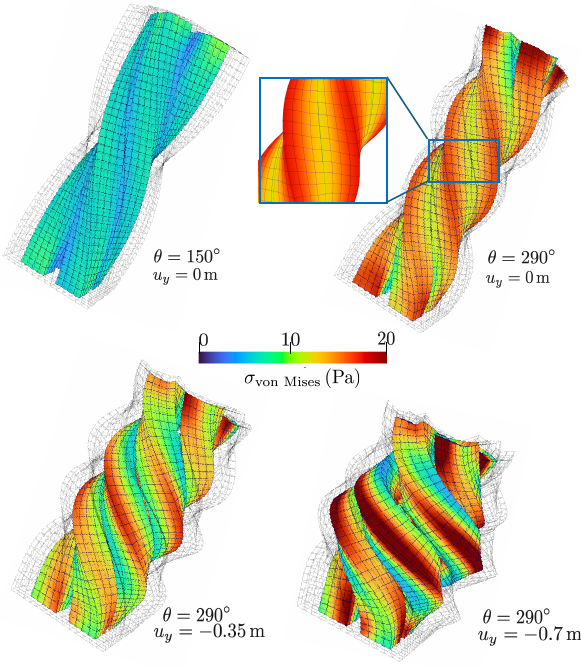}}
    \caption{Deformed configurations of multiple 3D columns 
    under combined torsional and compressive loading, with 
    von Mises stress contours at selected loading stages.} \label{fig:13}
\end{figure}

\begin{figure}[H]
    \centering
    \subfigure[]
    {\includegraphics[width=0.48\textwidth]
    {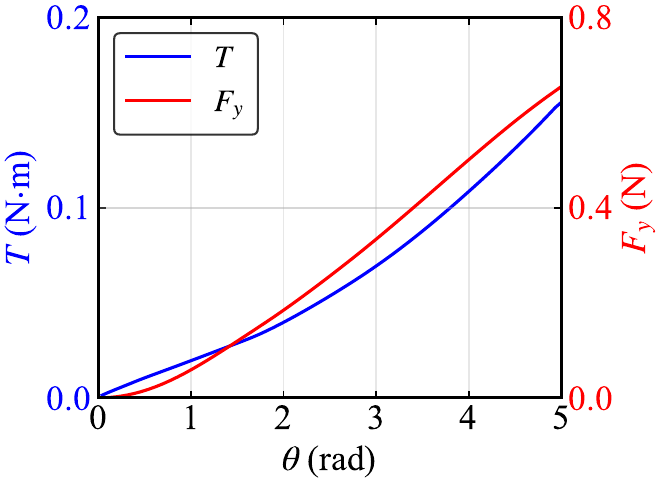}\label{fig:13.1.1}}
    \hfill
    \subfigure[]
    {\includegraphics[width=0.48\textwidth]
    {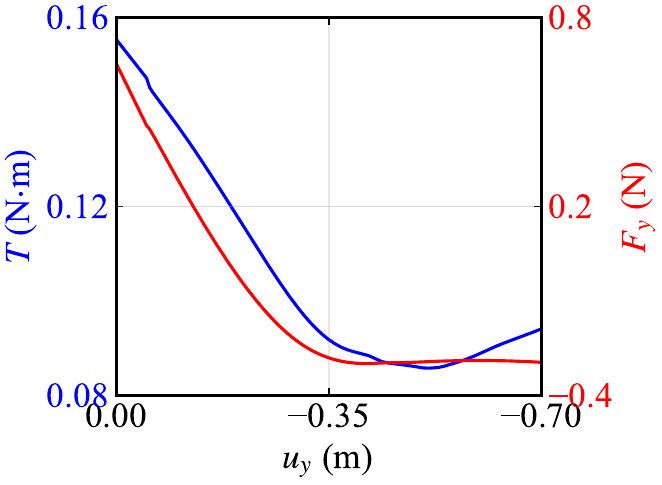}\label{fig:13.1.2}}
    \caption{Evolution of reaction torque $T$ and axial 
    reaction force $F_y$ under combined torsional and 
    compressive loading: (a) rotational loading; 
    (b) compressive loading.}
    \label{fig:13.1}
\end{figure}

Given the complexity of this three-dimensional contact problem, 
relatively large parameter values are adopted, with 
$\kappa_R = 100$, $\kappa_V = 10^{-5}$, and $\gamma_E = 10^{-4}$. 
For the tensile and compressive cases, $\theta$ is first 
increased from $0^\circ$ to $315^\circ$ and $290^\circ$, 
respectively, followed by axial displacements of $1\,\mathrm{m}$ in tension and $0.7\,\mathrm{m}$ in compression at fixed rotation angles $\theta$. Figs.~\ref{fig:12} and \ref{fig:13} present the deformed 
configurations and von Mises stress  $\sigma_{\mathrm{von\,Mises}}$ contours at selected axial displacements for the tensile and compressive cases, respectively. The corresponding evolution of the reaction torque $T$ and axial reaction force $F_y$ during the rotational and subsequent axial loading stages is shown 
in Figs.~\ref{fig:12.1} and \ref{fig:13.1}. During the rotational loading stage, the four columns gradually come into contact with each other, accompanied by an increase 
in both the reaction torque $T$ and the axial reaction force $F_y$, as shown in Figs.~\ref{fig:12.1}\subref{fig:12.1.1} and \ref{fig:13.1}\subref{fig:13.1.1}. In the subsequent tensile loading stage, the columns are pulled into closer contact, resulting in a continuous 
increase in both $T$ and $F_y$ (Fig.~\ref{fig:12.1}\subref{fig:12.1.2}). In contrast, axial compression gradually loosens the contact between the columns, leading to the formation of gaps, as observed in Fig.~\ref{fig:13}. Consequently, both $T$ and 
$F_y$ initially decrease, followed by a slight recovery in $T$ and a nearly constant $F_y$ at larger compressive displacements (Fig.~\ref{fig:13.1}\subref{fig:13.1.2}).

\subsection{Topology optimization of self-contacting structures}
\label{Sec:example:TO}
The continuous and differentiable nature of TMC makes it 
particularly well-suited for gradient-based topology 
optimization (TO), as it provides sensitivity information 
even before physical contact occurs, allowing contact 
interfaces to emerge naturally within the design domain. 
This potential was demonstrated by Bluhm et al.~\cite{Bluhm2021}, who introduced TMC into the field of TO. The automatic differentiation capabilities of JAX-FEM further facilitate the integration of the proposed TMC formulation into 
gradient-based TO without the need for manual sensitivity 
derivations. In this section, two numerical examples are 
presented to demonstrate the effectiveness of the proposed 
framework for contact-aware TO: a two-dimensional 
self-engaging hook structure~\cite{Frederiksen2024} and a 
three-dimensional contact-aware design 
problem~\cite{frederiksen2026matlab}. The density-based TO 
framework adopted in this work closely follows the approach 
described in~\cite{bendsoe2004topology}.

\subsubsection{Self-engaging 2D hooks}
\label{Sec:example:hooks}
\begin{figure}[H] \centering
    {\includegraphics[width=0.65\textwidth]{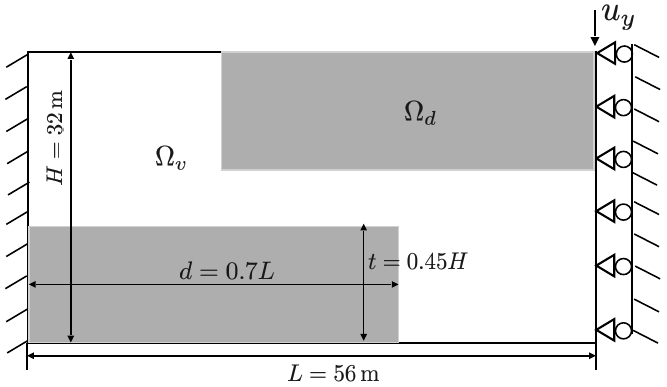}}
    \caption{Geometrical and mechanical setup for the self-engaging hook structure.} \label{fig:14}
\end{figure}

This example aims to design a self-engaging hook structure with low stiffness prior to contact and high resistance to further deformation once the hooks engage. The computational domain, shown in Fig.~\ref{fig:14}, consists of a design region $\Omega_d$ and a prescribed void region $\Omega_v$. The design region is divided into two subdomains of equal 
dimensions, with the right side clamped and the left side fixed. 
A vertical displacement $u_y=3t$ is prescribed along the top boundary. The objective is to maximize the vertical reaction force at the 
right clamped boundary, subject to a maximum volume constraint 
$V_{c,\max}=0.7$. A relatively large filter radius is adopted to avoid very slender members that can lead to local nonlinear buckling. The parameters of the third medium used in this simulation are $\gamma_E= \kappa_V= 10^{-5} $ and $\kappa_R=100$.

\begin{figure}[H] \centering
    {\includegraphics[width=0.9\textwidth]{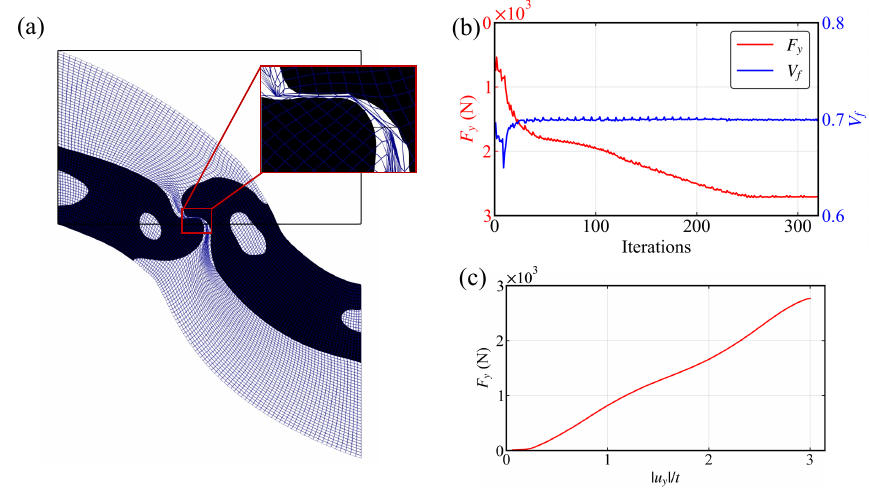}}
    \caption{Optimization results for the self-engaging hooks 
    with $u_0=3.0t$: 
    (a) optimized hook design in the deformed configuration 
    with a zoomed view of the contact region; 
    (b) evolution of the vertical reaction force $F_y$ 
    and volume fraction $V_f$ during optimization; 
    (c) force-displacement curve of the final optimized design.} \label{fig:15}
\end{figure}

The design obtained with a volume fraction $V_{c,\max}=0.7$
is depicted in Fig.~\ref{fig:15}(a). In the deformed configuration, 
the two hooks engage with each other. The magnified view 
reveals that the third medium between the contacting surfaces 
is highly compressed while maintaining mesh integrity through 
the regularization. Fig.~\ref{fig:15}(b) shows the evolution of the objective function (i.e., the vertical reaction force $F_y$) over the optimization iterations, while Fig.~\ref{fig:15}(c)  illustrates a qualitative loading history for the reaction force $F_y$ in the vertical direction on the right boundary as a function of the applied vertical displacement $u_y$.

\subsubsection{3D clamped square with boundary-contact}
\label{Sec:example:clamped square}
\begin{figure}[H] \centering
    {\includegraphics[width=0.7\textwidth]{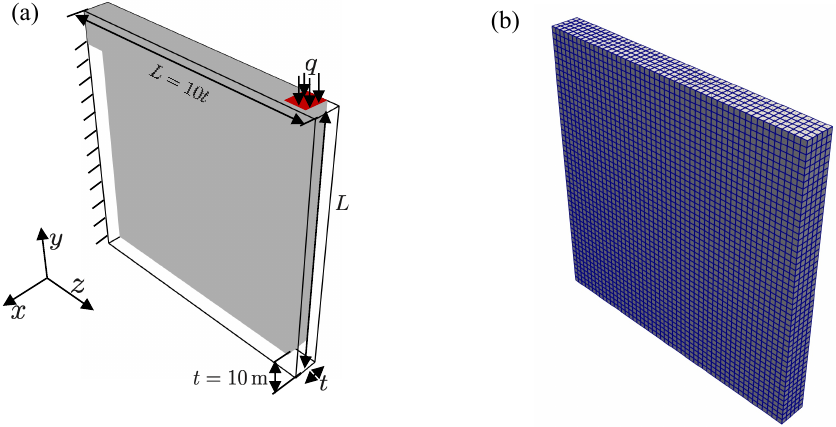}}
    \caption{Geometrical and mechanical setup for 3D clamped square with boundary contact.} \label{fig:16}
\end{figure}

The three-dimensional design problem, including its geometry 
and boundary conditions, is illustrated in Fig.~\ref{fig:16}. A downward surface traction is applied over the boundary $\Gamma_t$ of length $t=L/10$, with a final load magnitude of $|\boldsymbol{q}|=0.4\,\mathrm{N}$. Although solid material can only connect to the left face within a depth of $t$, the entire left face is clamped, thereby enabling load transfer through compression of the third medium. To further improve the convergence of the nonlinear solver, two additional layers of void elements are introduced along 
the right boundary, consistent with the observations in the 
C-shaped example in Sec.~\ref{Sec:example:C–shaped box}. The objective is to minimize the end-compliance, subject 
to a volume fraction constraint of $V_{c,\max}=0.7$.
For this example, the third-medium parameters are set to 
$\gamma_E=\kappa_V=10^{-5}$ and $\kappa_R=100$.

\begin{figure}[H] \centering
    {\includegraphics[width=0.9\textwidth]{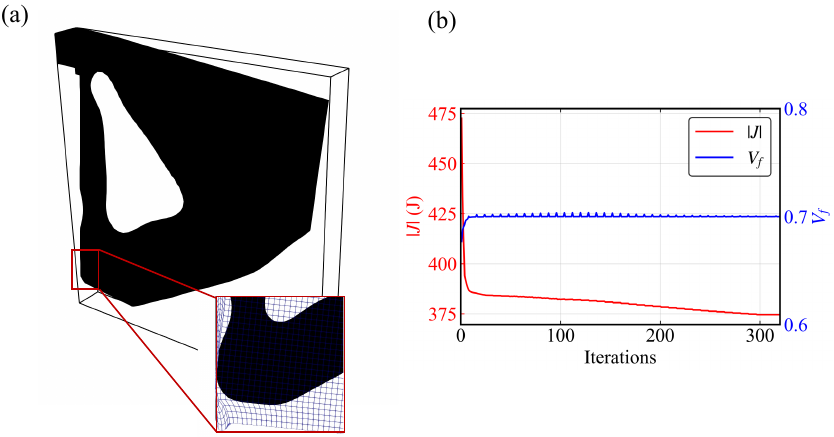}}
    \caption{Topology optimization results for a contact-aware 
    clamped structure: 
    (a) optimized design in the deformed configuration 
    with a zoomed view of the contact region; 
    (b) evolution of the end-compliance and volume fraction 
    $V_f$ during optimization.} \label{fig:17}
\end{figure}

The optimized material distribution is shown in Fig.~\ref{fig:17}(a), 
while Fig.~\ref{fig:17}(b) presents the evolution of the objective 
and constraint functions over the optimization iterations. 
The load is transferred through both the upper clamped region 
and the lower contact region.

\section{Conclusion}
\label{Sec:conclusion}
In this work, an element-wise incremental rotation regularization is developed for third medium contact in two and three dimensions. The proposed regularization penalizes deviations of the incremental rotation from its value at the element center, without directly
penalizing the symmetric part of the incremental displacement gradient. The formulation requires only first-order spatial derivatives of the displacement field and introduces no additional degrees of freedom. Several numerical examples involving large deformation contact and self-contact are investigated to assess the proposed formulation. Comparisons with deformation gradient averaging regularization show comparable deformation and contact responses in the considered benchmarks. The applicability of the proposed formulation to topology optimization involving self-contact is further demonstrated.  Future work may focus on extending the proposed formulation to frictional contact and contact-driven inverse design.

\section*{Acknowledgements}
\label{sec:acknowledgement}
This work was supported by National Natural Science Foundation of China (YSF 12402143, JRS N$\_$HKUST687/25), Research Grants Council of Hong Kong (ECS 26205024, CRF C7085-24G, C6002-24Y), and the Office of Knowledge Transfer of HKUST (BGF.2026.019).

\bibliographystyle{elsarticle-num}
\bibliography{bibliography.bib}

\begin{thebibliography}{10}
\expandafter\ifx\csname url\endcsname\relax
  \def\url#1{\texttt{#1}}\fi
\expandafter\ifx\csname urlprefix\endcsname\relax\def\urlprefix{URL }\fi
\expandafter\ifx\csname href\endcsname\relax
  \def\href#1#2{#2} \def\path#1{#1}\fi

\bibitem{wriggers2006computational}
P.~Wriggers, Computational contact mechanics, Springer, 2006.

\bibitem{wriggers1995finite}
P.~Wriggers, Finite element algorithms for contact problems, Archives of computational methods in engineering 2~(4) (1995) 1--49.

\bibitem{laursen2003computational}
T.~A. Laursen, Computational contact and impact mechanics: fundamentals of modeling interfacial phenomena in nonlinear finite element analysis, Springer Science \& Business Media, 2003.

\bibitem{bertsekas2014constrained}
D.~P. Bertsekas, Constrained optimization and Lagrange multiplier methods, Academic press, 2014.

\bibitem{papadopoulos1998lagrange}
P.~Papadopoulos, J.~Solberg, A lagrange multiplier method for the finite element solution of frictionless contact problems, Mathematical and computer modelling 28~(4-8) (1998) 373--384.

\bibitem{popp2009finite}
A.~Popp, M.~W. Gee, W.~A. Wall, A finite deformation mortar contact formulation using a primal--dual active set strategy, International Journal for Numerical Methods in Engineering 79~(11) (2009) 1354--1391.

\bibitem{hughes1976finite}
T.~J. Hughes, R.~L. Taylor, J.~L. Sackman, A.~Curnier, W.~Kanoknukulchai, A finite element method for a class of contact-impact problems, Computer methods in applied mechanics and engineering 8~(3) (1976) 249--276.

\bibitem{zavarise2009node}
G.~Zavarise, L.~De~Lorenzis, The node-to-segment algorithm for 2d frictionless contact: classical formulation and special cases, Computer Methods in Applied Mechanics and Engineering 198~(41-44) (2009) 3428--3451.

\bibitem{zavarise2009modified}
G.~Zavarise, L.~De~Lorenzis, A modified node-to-segment algorithm passing the contact patch test, International journal for numerical methods in engineering 79~(4) (2009) 379--416.

\bibitem{wriggers2013finite}
P.~Wriggers, J.~Schr{\"o}der, A.~Schwarz, A finite element method for contact using a third medium, Computational Mechanics 52~(4) (2013) 837--847.

\bibitem{frederiksen2026matlab}
A.~H. Frederiksen, O.~Sigmund, F.~Ferrari, A {Matlab} code for analysis and topology optimization with {Third Medium Contact}, Structural and Multidisciplinary Optimization 69~(8) (2026) 185.

\bibitem{Bluhm2021}
G.~L. Bluhm, O.~Sigmund, K.~Poulios, Internal contact modeling for finite strain topology optimization, Computational Mechanics 67~(4) (2021) 1099--1114.

\bibitem{DALKLINT2023116424}
A.~Dalklint, F.~Sjövall, M.~Wallin, S.~Watts, D.~Tortorelli, \href{https://www.sciencedirect.com/science/article/pii/S0045782523005480}{Computational design of metamaterials with self contact}, Computer Methods in Applied Mechanics and Engineering 417 (2023) 116424.

\bibitem{FALTUS2024117262}
O.~Faltus, M.~Horák, M.~Doškář, O.~Rokoš, \href{https://www.sciencedirect.com/science/article/pii/S0045782524005188}{Third medium finite element contact formulation for pneumatically actuated systems}, Computer Methods in Applied Mechanics and Engineering 431 (2024) 117262.

\bibitem{XU2026106617}
B.-B. Xu, T.~Xue, P.~Wriggers, \href{https://www.sciencedirect.com/science/article/pii/S0022509626001171}{Three-dimensional third medium contact model for hyperelastic contact and pneumatically actuated systems}, Journal of the Mechanics and Physics of Solids 213 (2026) 106617.

\bibitem{MEHTA2025118123}
S.~Mehta, K.~Poulios, \href{https://www.sciencedirect.com/science/article/pii/S0045782525003950}{Topology optimization of pneumatic soft actuators based on porohyperelasticity}, Computer Methods in Applied Mechanics and Engineering 444 (2025) 118123.

\bibitem{FREDERIKSEN2024117412}
A.~H. Frederiksen, O.~Rokoš, K.~Poulios, O.~Sigmund, M.~G. Geers, \href{https://www.sciencedirect.com/science/article/pii/S0045782524006674}{Adding friction to third medium contact: A crystal plasticity inspired approach}, Computer Methods in Applied Mechanics and Engineering 432 (2024) 117412.

\bibitem{BLUHM2023104552}
G.~L. Bluhm, O.~Sigmund, K.~Poulios, \href{https://www.sciencedirect.com/science/article/pii/S0020746223002044}{Inverse design of mechanical springs with tailored nonlinear elastic response utilizing internal contact}, International Journal of Non-Linear Mechanics 157 (2023) 104552.

\bibitem{Frederiksen2024}
A.~H. Frederiksen, O.~Sigmund, K.~Poulios, Topology optimization of self-contacting structures, Computational Mechanics 73~(4) (2024) 967--981.

\bibitem{FREDERIKSEN2025117595}
A.~H. Frederiksen, A.~Dalklint, O.~Sigmund, K.~Poulios, \href{https://www.sciencedirect.com/science/article/pii/S0045782524008491}{Improved third medium formulation for 3d topology optimization with contact}, Computer Methods in Applied Mechanics and Engineering 436 (2025) 117595.

\bibitem{WRIGGERS2025117740}
P.~Wriggers, J.~Korelc, P.~Junker, \href{https://www.sciencedirect.com/science/article/pii/S004578252500012X}{A third medium approach for contact using first and second order finite elements}, Computer Methods in Applied Mechanics and Engineering 436 (2025) 117740.

\bibitem{Wriggers2025}
P.~Wriggers, J.~Korelc, P.~Junker, First order finite element formulations for third medium contact, Computational Mechanics 76~(3) (2025) 829--845.

\bibitem{VONZABIENSKY2026104489}
M.~{von Zabiensky}, D.~R. Jantos, P.~Junker, \href{https://www.sciencedirect.com/science/article/pii/S0168874X25001787}{A fast and robust third medium contact approach using the neighbored element method}, Finite Elements in Analysis and Design 255 (2026) 104489.

\bibitem{VORWERK2027119416}
M.~Vorwerk, J.~Schröder, P.~Wriggers, \href{https://www.sciencedirect.com/science/article/pii/S0045782526006894}{A mixed finite element formulation for stabilized third medium contact}, Computer Methods in Applied Mechanics and Engineering 463 (2027) 119416.

\bibitem{DAHLBERG2026118801}
V.~Dahlberg, F.~Sjövall, A.~Dalklint, M.~Wallin, \href{https://www.sciencedirect.com/science/article/pii/S0045782526000757}{A rotation-based approach to third medium contact regularization}, Computer Methods in Applied Mechanics and Engineering 453 (2026) 118801.

\bibitem{faltus2026deformation}
O.~Faltus, M.~Amato, M.~Hor{\'a}k, Deformation gradient averaging regularization for third medium contact, Computer Methods in Applied Mechanics and Engineering 458 (2026) 119072.

\bibitem{haslinger1981contact}
J.~Haslinger, I.~Hlav{\'a}{\v{c}}ek, Contact between elastic bodies. ii. finite element analysis, Aplikace Matematiky 26~(4) (1981) 263--290.

\bibitem{xue2023jax}
T.~Xue, S.~Liao, Z.~Gan, C.~Park, X.~Xie, W.~K. Liu, J.~Cao, Jax-fem: A differentiable gpu-accelerated 3d finite element solver for automatic inverse design and mechanistic data science, Computer Physics Communications (2023) 108802.

\bibitem{jax2018github}
J.~Bradbury, R.~Frostig, P.~Hawkins, M.~J. Johnson, C.~Leary, D.~Maclaurin, G.~Necula, A.~Paszke, J.~Vander{P}las, S.~Wanderman-{M}ilne, Q.~Zhang, \href{http://github.com/google/jax}{{JAX}: composable transformations of {P}ython+{N}um{P}y programs}, computer software (2018).

\bibitem{Crisfield}
M.~A. Crisfield, Re-visiting the contact patch test, International Journal for Numerical Methods in Engineering 48~(3) (2000) 435--449.

\bibitem{taylor1991patch}
R.~L. Taylor, P.~Papadopoulos, On a patch test for contact problems in two dimensions, Computational methods in nonlinear mechanics (1991) 690--702.

\bibitem{bendsoe2004topology}
M.~P. Bends{\o}e, O.~Sigmund, Topology Optimization: Theory, Methods, and Applications, 2nd Edition, Springer, Berlin, Heidelberg, 2004.

\end{thebibliography}

\end{document}